# Fabrication of NbTiN Thin Films by DC Magnetron Sputtering: Influence of Deposition Pressure on Microstructure, Defects, and Superconductivity

**Authors:** Bharath Reddy Lakki Reddy Venkata[a], Aleksandr Zubtsovskii[a*], Sebastian Klug[b], Maciej Oskar Liedke[b], Eric Hirschmann[b], Andreas Wagner[b], Maik Butterling[c], Matteo Lazzari[d], Dorothea Fonnesu[d], Cristian Pira[d], and Xin Jiang[a,]

[a] University of Siegen, Chair of Surface and Materials Technology, Siegen, 57076, Germany

[b] Helmholtz-Zentrum Dresden-Rossendorf, Institute of Radiation Physics, Dresden, 01328, Germany

[c] Delft University of Technology, Reactor Institute Delft, Delft, 2629, The Netherlands

[d] National Institute for Nuclear Physics, Legnaro, 35020, Italy

## Abstract:

NbTiN thin films were deposited by reactive direct current magnetron sputtering (DCMS) at different deposition pressures while keeping the other process parameters constant. Increasing the deposition pressure changed the film morphology from compact, closely packed columns to a more pronounced columnar structure and caused a texture transition from a dominant (200) to (111) orientation. Positron annihilation lifetime spectroscopy (PALS) and Doppler broadening spectroscopy (DBS) revealed that both the average positron lifetime ($\tau_{av}$) and S-parameter increase with deposition pressure, indicating the formation of larger or possibly more concentrated vacancy-type defects, which may include defects associated with grain boundaries and their intersections. This defect evolution correlates with a decrease in the superconducting transition temperature ($T_c$), confirming an inverse relationship between vacancy-type defects and superconducting performance in DCMS-grown NbTiN films. These results show that the correlation between defects ($\tau_{av}$) and $T_c$ is reproducible across different sputtering processes and highlight the importance of defect control for superconducting and quantum-device applications.

## 1. Introduction

Niobium titanium nitride (NbTiN) is a promising superconducting thin-film material because it combines a relatively high superconducting transition temperature ($T_c$) with good chemical and thermal stability [1–3]. These features make NbTiN attractive for superconducting and quantum-device applications, including superconducting radio-frequency (SRF) cavities, semiconductor-insulator-semiconductor (SIS) devices, resonators, and photon detectors [4–9]. However, the superconducting performance of NbTiN thin films is highly dependent on the deposition processes, since variations in film composition, microstructure, texture, residual stress, and defect structure can directly affect $T_c$ [10–13]. Reactive DC magnetron sputtering (DCMS) is a widely used method for preparing NbTiN films because it is simple, scalable, and suitable for controlled thin-film growth [14–16]. In such a process, NbTiN films are deposited either from an NbTi alloy target or by co-sputtering from separate Nb and Ti targets in an $Ar/N_2$ atmosphere. The resulting film properties are highly sensitive to sputtering conditions, including deposition pressure, nitrogen content, discharge behaviour, substrate temperature and bias, substrate type, and process stability [13,17].

Early studies on NbTiN thin films mainly focused on RF applications. Di Leo et al. [18] prepared DC magnetron-sputtered $(Nb_{1-x}Ti_x)N$ films and showed their potential as an alternative to NbN. High $T_c$ values of about 16–17 K were reported for films with $x \leq 0.5$, while Ti addition was shown to reduce the normal-state resistivity. These results established NbTiN as a suitable candidate for low-resistance superconducting coatings. NbTiN coatings were subsequently investigated by Bosland et al. [19], who reported $T_c \approx 16.08$ K for $Nb_{0.70}Ti_{0.30}N$. The optimised coating exhibited an RF surface resistance of about 1600 nΩ at 4 GHz and 4.2 K, approximately three times lower than that of Nb under comparable conditions. Subsequent studies showed that the superconducting properties of DCMS-grown NbTiN films are strongly governed by reactive sputtering conditions. Matsunaga et al. [20] reported NbTiN films on quartz substrates with $T_c \approx 15$ K and a resistivity of about 100 μΩ cm. Their work showed that cathode voltage elevation during reactive sputtering can be used as a practical indicator for controlling film quality and reproducibility. The role of substrate temperature was later demonstrated for DCMS-sputtered NbTiN films on oxidised Si [21]. Increasing the substrate temperature to 450 °C improved the superconducting and surface properties, resulting in films with $T_c > 16$ K, smooth surfaces, and a short penetration depth of about 200 nm at 10 K. Substrate selection and multilayer design have also been explored for SRF-related NbTiN coatings. DC reactive-sputtered NbTiN films were deposited on MgO(100), $Al_2O_3$, $AlN/Al_2O_3$, and AlN ceramic substrates [22]. The highest $T_c \approx 16.1$ K was obtained on MgO(100), whereas the other substrates resulted in lower $T_c$. In addition to substrate and temperature effects, process stability during reactive DC sputtering is critical for obtaining high-quality NbTiN films. The discharge I–V characteristics were shown to strongly influence the reactive sputtering behaviour of NbTiN [23]. Films with $T_c > 15$ K were obtained through stable operation in the hysteresis-free transition region between metallic and compound sputtering. Recent studies have emphasised the importance of nitrogen content and deposition temperature in reactive DCMS-grown NbTiN films. Optimising the $Ar/N_2$ ratio and discharge current produced stoichiometric cubic-phase films with $T_c \approx 15.8$ K on MgO and 15.3 K on $SiO_2/Si$, whereas nitrogen deficiency or excess caused lattice distortion and reduced $T_c$ [24]. Similarly, increasing the deposition temperature from room temperature to 600 °C transformed the films from amorphous to crystalline and increased $T_c$ up to 15.3 K, with reduced superconducting fluctuations [25].

Beyond microstructural and compositional optimisation, vacancy-type defects can also influence the superconducting properties of NbTiN. Such defects may disturb the lattice and weaken electron–phonon coupling, thereby reducing $T_c$ [26–29]. In our recent work [12], Positron Annihilation Lifetime Spectroscopy (PALS) and Doppler Broadening Spectroscopy (DBS) were used to directly correlate vacancy-type defects with the superconducting properties of high-power impulse magnetron sputtering (HiPIMS)- grown NbTiN thin films. PALS provides information on open-volume defects through characteristic time constants representing the recombination time of positrons and electrons, i.e. positron lifetime components, and the average positron lifetime, which indicates a weighted average defect size, hence in fact reflecting defect size convoluted with defect concentration. Similarly, DBS gives complementary information on vacancy-type defects through the S-parameter. The results showed that higher $T_c$ values are generally associated with denser microstructures, lower open-volume defect concentration, smaller vacancy-type defects, and favourable (200) texture, with an optimised film reaching $T_c \approx 15.49$ K. This study demonstrated the importance of defect-sensitive analysis for understanding the superconducting behaviour of NbTiN thin films. Although deposition pressure has been widely studied as an important parameter in sputtered NbTiN thin films, its influence has mainly been discussed in terms of morphology, crystallinity, texture, stress, roughness, and superconducting properties. However, the relationship between deposition pressure, vacancy-type defects, and $T_c$ has not yet been clearly established for DCMS-grown NbTiN films. Therefore, the present work investigates whether the defect–superconductivity relationship observed in HiPIMS-grown NbTiN films is also valid for reactive DCMS-grown NbTiN films, with a particular focus on the role of deposition pressure. Here, deposition pressure was systematically varied while the other process parameters were kept constant, allowing its effect on microstructure, residual stress, vacancy-type defects, and $T_c$ to be directly evaluated.

## 2. Experimental

NbTiN thin films were deposited on Si (100) substrates of $1.5 \times 1.5$ $cm^2$ by DCMS using the CemeCon CC800 commercial coating system. An NbTi alloy target ($100 \times 100 \times 9$ $mm^3$) with a composition of 80/20 wt.% Nb/Ti and a purity of 99.95% was used as the sputtering source, and $Ar/N_2$ gas mixture was utilised as the reactive process gas. Before deposition, the chamber was evacuated to a base pressure of $5 \times 10^{-7}$ mbar. The deposition pressure was varied from $5 \times 10^{-3}$ to $1.8 \times 10^{-2}$ mbar, while the remaining deposition parameters were kept constant to isolate the effect of pressure on the film properties. The cathode power was fixed at 400 W, the nitrogen fraction at 9%, the substrate bias at 50 V, and the substrate temperature at ~ 290 °C. Prior to film growth, the NbTi target was sputtered in an Ar atmosphere to remove surface oxides and contaminants. During deposition, Ar and $N_2$ were introduced into the chamber through mass flow controllers. The total working pressure was monitored using a feedback-regulated Baratron gauge and adjusted by the gas-flow control system, while the $N_2$ fraction was kept constant at 9%. After deposition, the samples were used for microstructural, structural, defect, and superconducting property characterisation.

The surface and cross-sectional morphologies of the films were examined using a Zeiss Ultra 55 scanning electron microscope equipped with an InLens secondary-electron detector, operated at an accelerating voltage of 10 kV and a working distance of approximately 3 mm. Cross-sectional images were obtained from cleaved samples and used to evaluate the film thickness and growth morphology. Elemental analysis was performed by energy-dispersive X-ray spectroscopy attached to the SEM to confirm the presence of Nb, Ti, and N in the deposited films. The surface topography was analysed using a Halcyonics XE-100 atomic force microscope operated in non-contact mode. AFM images were recorded over an area of $2.5 \times 2.5$ $\mu m^2$, and the root-mean-square surface roughness, $S_q$, was determined from the measured surface profiles. The crystallographic structure of the films was analysed using a Panalytical Empyrean X-ray diffractometer with Cu Kα radiation ($\lambda = 1.5406$ Å) and a Ni filter. The measurements were performed in $\theta$–$2\theta$ Bragg–Brentano geometry at 40 kV and 40 mA. A fixed 1° divergence slit, 10 mm mask, and 0.04 rad Soller slits were used together with a PIXcel3D detector. The diffraction patterns were recorded over a $2\theta$ range of 20 – 95°, with a step size of 0.013° and a counting time of approximately 48 s per step. The obtained diffraction patterns were used for phase identification and to evaluate pressure-dependent changes in texture and peak position. The crystallite size was estimated from the full width at half maximum of the diffraction peaks using the Scherrer equation [30]:

$$D = K\lambda/(\beta \cos\theta) \tag{1}$$

where $\lambda$ the X-ray wavelength, $\beta$ the full width at half maximum, and $\theta$ the Bragg angle, and $K \approx 0.9$ the shape factor, adopted following the usual Scherrer convention and consistent with reported cubic NbN films [31]. Vacancy-type defects were investigated using positron annihilation spectroscopy (PAS methods). Variable energy-PALS measurements were performed at the Mono-energetic Positron Source (MePS) beamline at the radiation source ELBE, HZDR, Germany [32,33]. PALS was used to characterise vacancy-type defects by analysing positron lifetimes in films [34]. The lifetime spectra were evaluated using a multi-component fit non-linear least-squares fitting method [35]; however, the discussion is focused on the main lifetime components, $\tau_1$ and $\tau_2$, and their relative intensities, $I_1$ and $I_2$, since additional longer lifetime components showed negligible intensities. The lifetime values provide information about the size of open-volume defects, while the corresponding intensities indicate the relative contribution of different positron trapping sites. The average positron lifetime, $\tau_{av}$, was calculated as an intensity-weighted average of the individual lifetime components, $\tau_{av} = \Sigma\tau_i I_i$, and therefore depends on both the defect size and the relative intensity of each lifetime component. DBS measurements were conducted on the same samples at the slow-positron beamline SPONSOR, using positrons emitted from a $^{22}Na$ radioactive source. DBS was used as a complementary technique to evaluate the relative concentration of open-volume defects using the S-parameter, while the W-parameter was used to follow changes in the local defect environment [33,36]. The experimental background, measurement procedures, and data analysis methods for PALS and DBS have been described in detail in our recently published work [12] and are therefore not repeated here. The superconducting transition temperature, $T_c$, was measured inductively at INFN–Legnaro National Laboratories, Italy, using a contactless double-coil setup. The superconducting transition was detected from the change in the induced magnetic response during cooling. The working principle and experimental details of this inductive $T_c$ measurement setup have been described elsewhere [37]. The $T_c$ value was determined from the midpoint of the transition, and the transition width was evaluated from the 90–10% range of the normalised signal. The obtained $T_c$ values were correlated with the microstructure, crystallographic texture, and vacancy-type defect characteristics of the films.

## 3. Results and Discussion

The surface and cross-sectional SEM images of NbTiN thin films deposited at different pressures are shown in Fig. 1. This allows a direct comparison of the pressure-dependent film growth behaviour. The selected SEM images correspond to approximately $5 \times 10^{-3}$, $1 \times 10^{-2}$, and $1.5 \times 10^{-2}$ mbar.

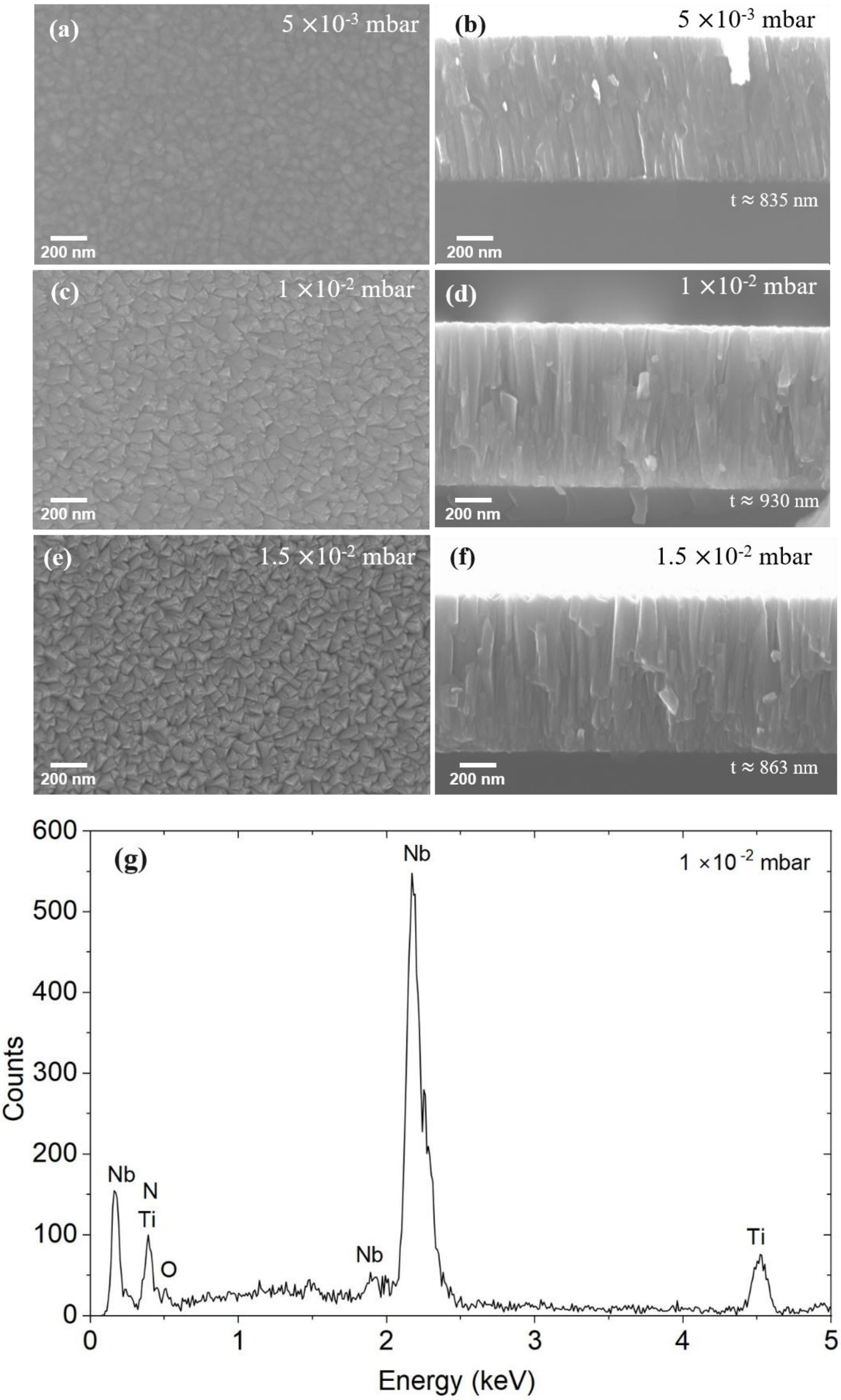

**Fig. 1**. Surface and cross-sectional SEM images of DCMS-grown NbTiN thin films deposited at different deposition pressures: $5 \times 10^{-3}$ mbar (a, b), $1 \times 10^{-2}$ mbar (c, d), and $1.5 \times 10^{-2}$ mbar (e, f). A representative EDX spectrum of the film deposited at $1 \times 10^{-2}$ mbar is shown in (g).

At the lowest deposition pressure of $5 \times 10^{-3}$ mbar (Fig. 1(a, b)), the film exhibits a smooth and compact surface morphology. The surface grains appear rounded and are relatively uniformly distributed over the film surface. The cross-sectional SEM image reveals a compact columnar structure, in which the columns are closely packed, and no pronounced intercolumnar voids are visible. The film thickness is ~ 835 nm. This dense morphology can be attributed to the longer mean free path of the sputtered species at low pressure. Under these conditions, the sputtered particles undergo fewer gas-phase collisions before reaching the substrate and therefore retain higher kinetic energy. This promotes adatom mobility and surface diffusion, resulting in compact and well-connected film growth.

When the pressure is increased to $1 \times 10^{-2}$ mbar (Fig. 1(c, d)), the surface morphology becomes more pronounced compared with the low-pressure film. The grains appear larger and less rounded, with more clearly defined boundaries. Some grains also show shared edges, suggesting partial coalescence and a more faceted surface morphology. The cross-sectional SEM image still confirms continuous film growth, with a film thickness of ~ 930 nm. However, the columnar features become more visible at this pressure. This indicates that increasing the deposition pressure modifies the growth mode by reducing the energy of the arriving species. The increased gas-phase collisions lower the kinetic energy of the sputtered particles, which limits adatom mobility and promotes a more distinct columnar microstructure. At a higher pressure of about $1.5 \times 10^{-2}$ mbar (Fig. 1(e, f)), the film exhibits a more developed columnar morphology. The surface is covered by faceted grain tops with a pyramid-like appearance, indicating stronger competitive columnar growth. The cross-section also shows more pronounced columns compared with the lower-pressure films. The film thickness decreases slightly to ~ 863 nm, which can be attributed to enhanced gas-phase scattering at higher pressure. Frequent collisions reduce the energy and direct flux of sputtered species reaching the substrate, leading to a lower effective deposition rate and promoting a more faceted columnar growth morphology. The representative EDX spectrum in Fig. 1(g) confirms the presence of Nb, Ti, and N in the film deposited at $1 \times 10^{-2}$ mbar. A weak oxygen signal was also detected in this sample, whereas weak carbon signals were observed only in some of the other films. These minor signals are attributed to surface oxidation and contamination during sample handling and ambient exposure. The formation of the cubic NbTiN phase was confirmed by XRD. Overall, higher deposition pressure promotes a more pronounced and faceted columnar morphology, mainly due to increased gas-phase scattering and reduced adatom mobility.

The AFM images in Fig. 2 show the pressure-dependent surface topography of the DCMS-grown NbTiN films. At $5 \times 10^{-3}$ mbar (Fig. 2(a)), the film exhibits a fine and relatively uniform surface, with a low roughness of $S_q = 2.76 \pm 0.08$ nm. This agrees well with the compact morphology observed in the SEM images. When the pressure is increased to $1 \times 10^{-2}$ mbar (Fig. 2(b)), the surface features become more pronounced, and the roughness increases significantly to $S_q = 7.21 \pm 0.34$ nm. This indicates stronger grain development and larger height differences between neighbouring surface features. At $1.5 \times 10^{-2}$ mbar (Fig. 2(c)), the roughness decreases to $S_q = 4.56 \pm 0.29$ nm, but the surface morphology remains clearly different from the low-pressure film. The AFM image shows sharper, more angular features, which is consistent with the faceted grain tops observed in the SEM image (Fig. 1(e, f)). The lower $S_q$ value compared with the intermediate-pressure film may indicate that the height distribution becomes more uniform, although the surface still contains sharp-edged faceted features.

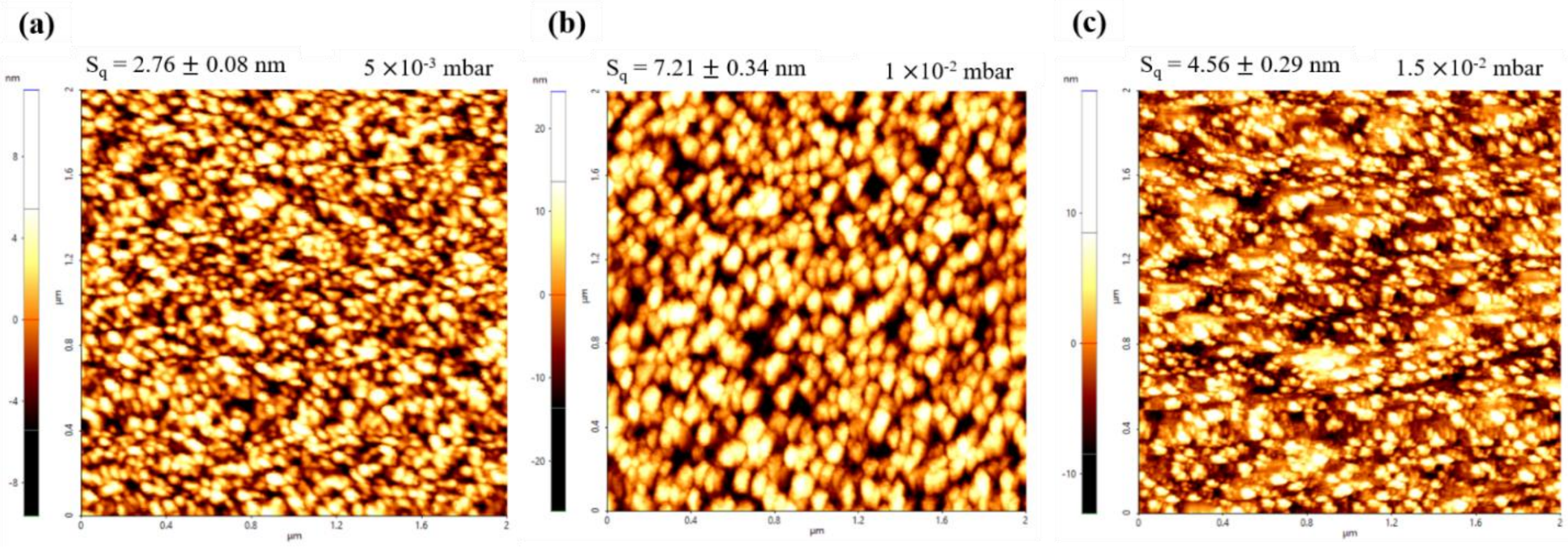

**Fig. 2.** AFM surface topography of DCMS-grown NbTiN thin films deposited at different deposition pressures: (a) $5 \times 10^{-3}$ mbar, (b) $1 \times 10^{-2}$ mbar, and (c) $1.5 \times 10^{-2}$ mbar.

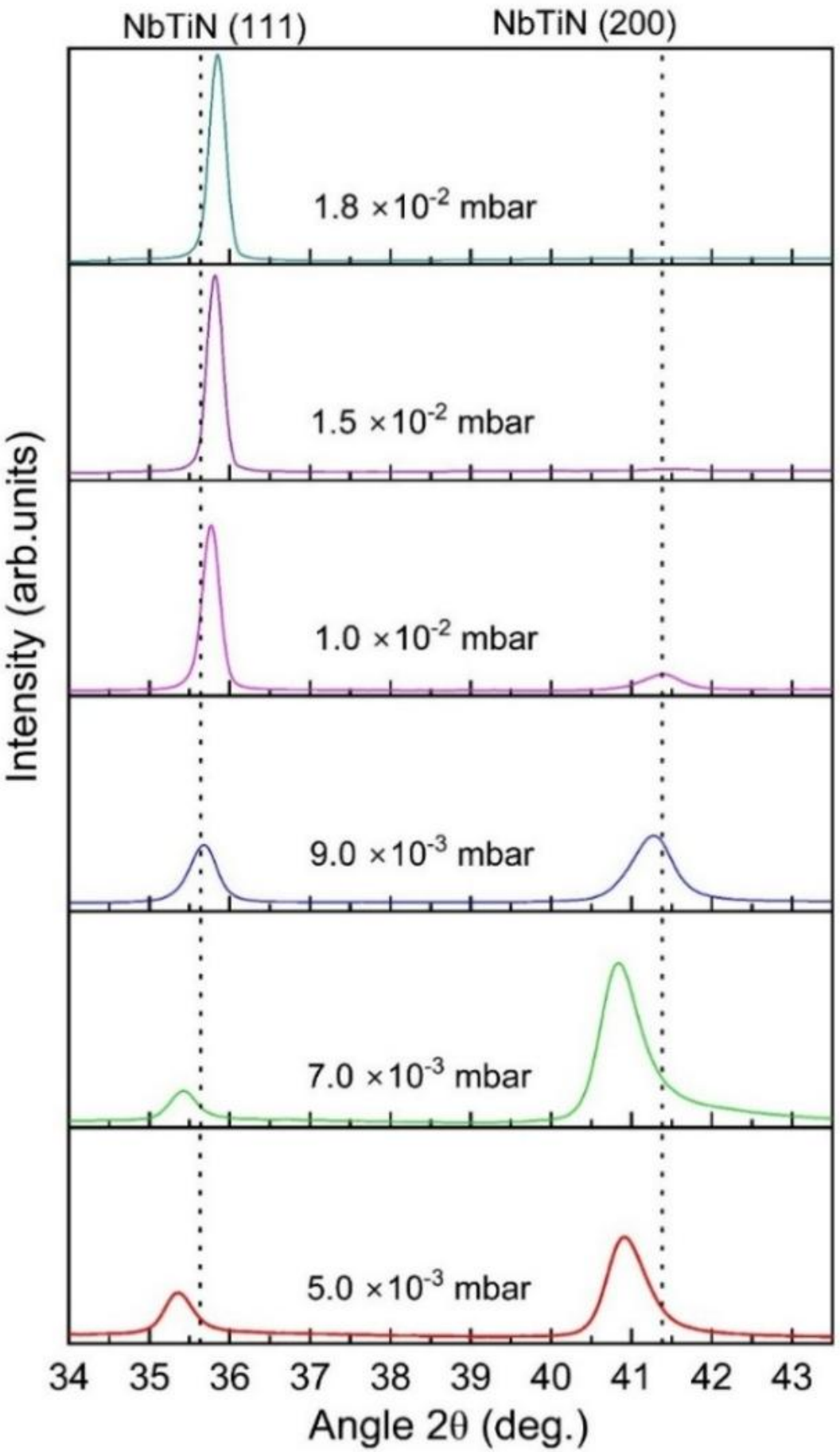

**Fig. 3.** XRD patterns of DCMS-grown NbTiN thin films deposited at different deposition pressures. The dashed lines indicate the reference positions of the NbTiN (111) and NbTiN (200) reflections.

The XRD patterns in Fig. 3 show that all films exhibit diffraction peaks corresponding to the cubic $\delta$-NbTiN phase [38]. At lower deposition pressures, especially $5 \times 10^{-3}$ mbar and $7 \times 10^{-3}$ mbar, the NbTiN (200) reflection is dominant, while the NbTiN (111) peak is relatively weak. With increasing pressure, the preferred orientation changes gradually. At $9 \times 10^{-3}$ mbar, both reflections are visible, whereas at $1 \times 10^{-2}$ mbar and above, the NbTiN (111) peak becomes dominant and the NbTiN (200) reflection is strongly reduced or nearly absent. In addition to the texture change, a pressure-dependent peak shift is also observed. At lower deposition pressures, the diffraction peaks are shifted slightly to lower $2\theta$ values compared with the reference positions, suggesting an enlarged out-of-plane lattice spacing. This is commonly associated with compressive in-plane stress caused by energetic particle bombardment during film growth [39]. This is also reflected in the calculated lattice parameter, which decreases from ~ 4.40 Å at $5 \times 10^{-3}$ mbar to ~ 4.34 Å at $1.8 \times 10^{-2}$ mbar. The estimated crystallite size shows an increasing trend with deposition pressure, increasing from approximately 18 nm at lower pressures to around 36 nm at higher pressures. With increasing deposition pressure, the peaks shift towards higher $2\theta$ values, indicating a reduction of compressive stress and a possible transition towards tensile stress. This can be attributed to the reduced energy of the arriving species, which weakens atomic peening and favours a more columnar growth structure [40]. In such films, grain-boundary relaxation may cause lateral contraction of the growing film. Since this contraction is constrained by the substrate, tensile stress can develop.

The vacancy-type defect evolution in the DCMS-grown NbTiN films was investigated using PALS and DBS, as shown in Figs. 4 and 5. The depth-resolved PALS profiles in Fig. 4(a) show that the average positron lifetime, $\tau_{av}$, increases with increasing deposition pressure. The films deposited at lower pressures, especially $5 \times 10^{-3}$ and $7 \times 10^{-3}$ mbar, exhibit the lowest $\tau_{av}$ values, indicating smaller vacancy-type defects. In contrast, the films deposited at higher pressures show higher $\tau_{av}$ values, suggesting larger open-volume defects. The DBS results in Fig. 4(b) show a similar pressure-dependent trend. The S-parameter increases with deposition pressure, indicating an increase in effective defect concentration. The high-energy region of the DBS profiles is convoluted with the substrate contribution; therefore, the comparison of the films is mainly based on the near-surface film region.

A detailed comparison is shown in Fig. 5, where the PAS parameters are plotted at $E_p = 6$ keV, representing a depth of about 95 nm. The S-parameter increases steadily with deposition pressure, while the W-parameter decreases. This inverse behaviour indicates an increasing concentration and/or size of open-volume defects, without a major change in the local defect chemistry. The latter is concluded based on a general inverse relation between both parameters [41].

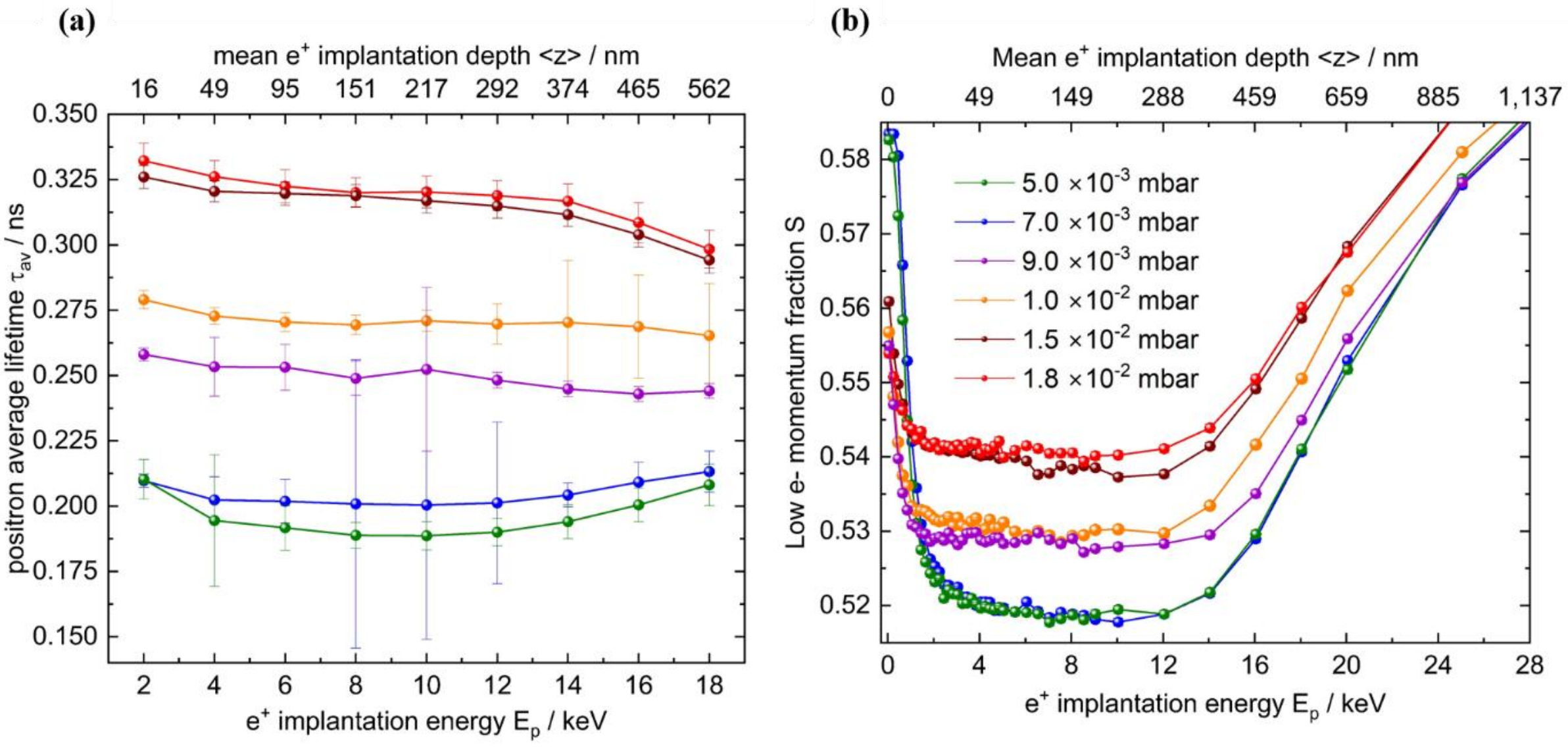

**Fig. 4.** Depth-resolved positron annihilation results of DCMS-grown NbTiN thin films deposited at different deposition pressures: (a) average positron lifetime, $\tau_{av}$, obtained from PALS, and (b) low-momentum fraction, S, obtained from DBS.

The $\tau_1$ component (Fig. 5(c)) represents the smaller vacancy-type defects. At low deposition pressures, $\tau_1$ lies close to the monovacancy range [12], and its high relative intensity $I_1$ (Fig. 5(d)) shows that these smaller defects are the dominant positron trapping sites. With increasing pressure, $\tau_1$ shifts above the monovacancy range, indicating that the smaller defect component also becomes larger. At the same time, $I_1$ decreases, showing that the contribution of these smaller defects becomes less dominant. The $\tau_2$ component (Fig. 5(e)) represents larger open-volume defects, such as vacancy clusters, located most likely at grain boundaries, similarly to $\tau_1$ related defects. The SEM and AFM data indicate certain irregularities in size and morphology, which are here reflected as two distinct but average defect sizes. Although $\tau_2$ does not increase monotonically over the whole pressure range, it remains high at medium and high pressures. More importantly, its relative intensity $I_2$ (Fig. 5(f)) increases strongly with deposition pressure. This indicates that a larger fraction of positrons annihilates at larger open-volume defects. Since $\tau_{av}$ (Fig. 5(g)) is an intensity-weighted average of the lifetime components, the increase in $I_2$, together with the gradual increase in $\tau_1$, leads to the observed increase in $\tau_{av}$ at higher deposition pressures.

The pressure-dependent defect evolution is directly reflected in the superconducting behaviour. As shown in Fig. 5(a, g, h), $\tau_{av}$ and S increase with deposition pressure, while $T_c$ decreases. This inverse correlation suggests that vacancy agglomerates and, in general, higher open volumes or larger defect concentration are detrimental to the superconducting properties. At higher pressures, the shorter mean free path increases gas-phase scattering and lowers the energy of the arriving species. This reduces adatom mobility and promotes a more columnar microstructure with increased grain-boundary volume. As a result, open-volume defects become more pronounced, reducing film connectivity and leading to a lower $T_c$. Overall, the PAS results confirm that increasing deposition pressure promotes the enlargement of smaller vacancy-type defects and increases the relative contribution of larger open-volume defects, with the latter possibly arising from grain boundaries. This defect evolution correlates with the reduced $T_c$ of the DCMS-grown NbTiN films.

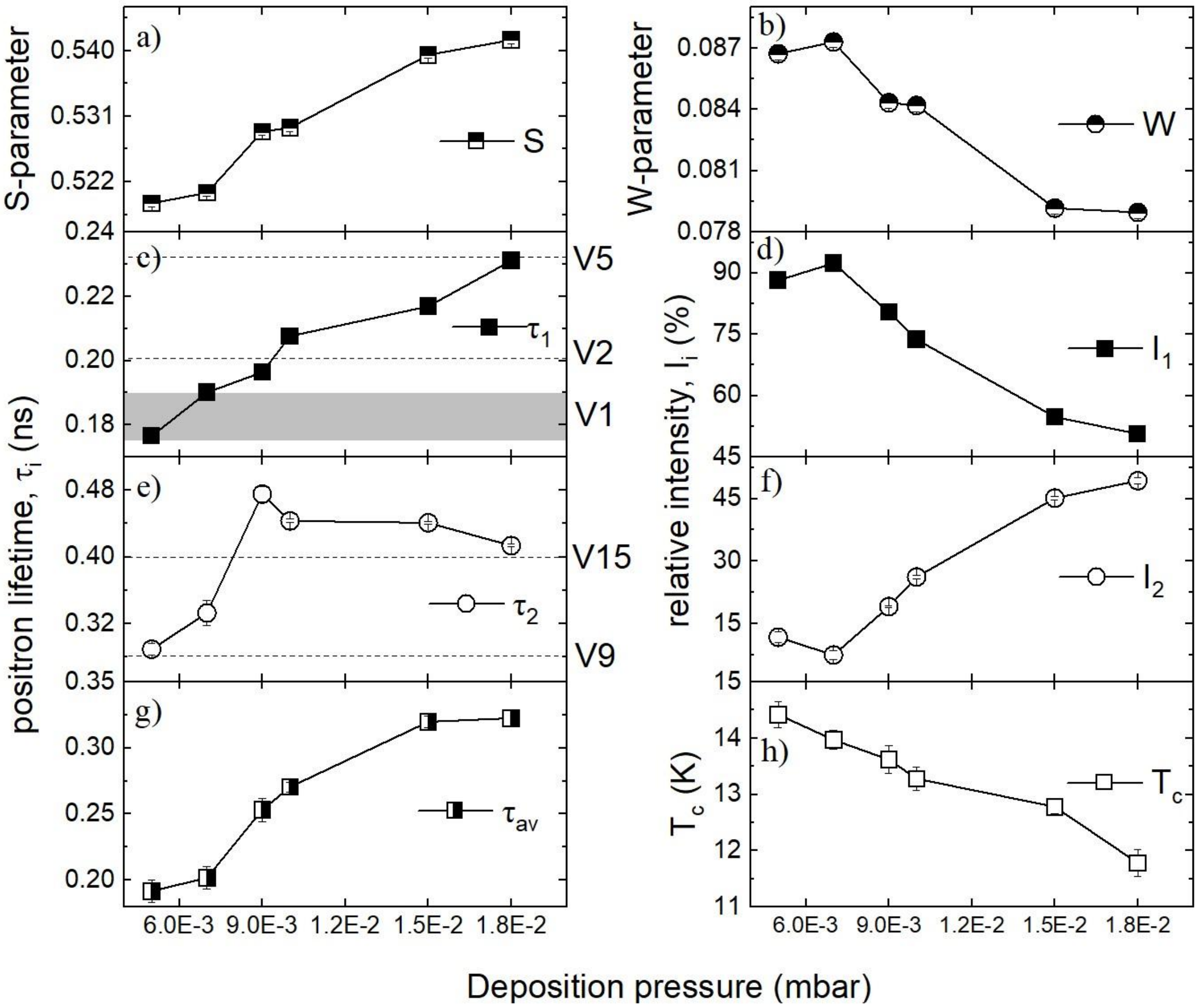

**Fig. 5.** Correlation between DBS parameters S (a) and W (b), PALS lifetime components $τ_1$ (c) and $τ_2$ (e), their relative intensities $I_1$ (d) and $I_2$ (f), average positron lifetime $τ_{av}$ (g), and $T_c$ (h) as a function of deposition pressure. The values were evaluated at a positron implantation energy of $E_p = 6$ keV, corresponding to a mean implantation depth of ~ 95 nm. The ranges of defect sizes (V1=monovacancy, V2=divacancy, etc.) represent a lower and higher threshold value depending on the model parametrisation method (for more details see [12]).

## 4. Conclusion

In this work, reactive DCMS-grown NbTiN thin films were systematically studied as a function of deposition pressure, with a particular focus on linking microstructure, vacancy-type defects, and superconducting performance. Increasing the pressure changed the films from compact, (200)-oriented structures to more pronounced columnar films with dominant (111) texture, reduced compressive stress, and higher open-volume defect concentration. PALS and DBS showed that both the average positron lifetime and S-parameter increase with pressure, while $T_c$ decreases. Analysis of the individual lifetime components further indicated an enlargement of the smaller-defect component and an increased relative contribution of larger open-volume defects, likely associated with grain boundaries and their intersections. This confirms an inverse correlation between the average size of vacancy-type defects and superconducting performance in DCMS-grown NbTiN films. Together with our previous HiPIMS study [12], these results evidence that the defect–$T_c$ relationship is reproducible across different sputtering processes and that controlling the vacancy-type defect landscape is essential for optimising NbTiN thin films for superconducting and quantum-device applications.

## Author Contributions

Bharath Reddy Lakki Reddy Venkata contributed to the conceptualisation, methodology, investigation, data curation, validation, visualisation, writing of the original draft, and review and editing of the manuscript. Aleksandr Zubtsovskii, Sebastian Klug, and Maciej Oskar Liedke contributed to the conceptualisation, methodology, investigation, data curation, validation, visualisation, and manuscript review and editing. Eric Hirschmann, Andreas Wagner, Maik Butterling, Matteo Lazzari, Dorothea Fonnesu, and Cristian Pira contributed to investigation, data curation, validation, and manuscript review and editing. Xin Jiang contributed to the conceptualisation, methodology, supervision, funding acquisition, resources, and manuscript review and editing.

## Acknowledgements

This work was funded by the European Union’s Horizon Europe Pathfinder programme through the QUADRATURE project (Project No. 101099697) and by the Bundesministerium für Bildung und Forschung (BMBF), in collaboration with Deutsches Elektronen-Synchrotron (DESY), through the NOVALIS project (NOVel ACcelerator technology for efficient LIght Sources, Grant No. 05K22PSB). The authors acknowledge the MePS facility at Helmholtz-Zentrum Dresden-Rossendorf (HZDR), Dresden, for positron annihilation spectroscopy measurements, and INFN–Legnaro National Laboratories for superconducting transition temperature ($T_c$) measurements. The authors further thank Stefan Wagener from the University of Siegen for his valuable technical support during thin-film deposition using the CC800 coating system and for maintaining the related experimental infrastructure.

## Declaration of competing interest

The authors declare that they have no known competing financial interests or personal relationships that could have influenced the work reported in this paper.

## Data availability

Data will be made available on request.